\documentclass{article}
\usepackage{iclr2027_conference,times}
\usepackage{natbib}
\usepackage{float}

\usepackage{amsmath,amsfonts,bm}

\def\eqref#1{equation~\ref{#1}}
\def\1{\bm{1}}

\DeclareMathAlphabet{\mathsfit}{\encodingdefault}{\sfdefault}{m}{sl}
\SetMathAlphabet{\mathsfit}{bold}{\encodingdefault}{\sfdefault}{bx}{n}

\usepackage{hyperref}
\usepackage{url}

\usepackage{booktabs}
\usepackage{array}
\usepackage{colortbl}

\usepackage{algorithm}
\usepackage{algpseudocode}
\usepackage{amsmath,amssymb}

\usepackage{tabularx}

\usepackage{xcolor}
\usepackage{colortbl}
\usepackage{makecell}
\definecolor{skiprope}{HTML}{E6ECF7}

\usepackage{graphicx}
\usepackage{subcaption}
\usepackage{wrapfig}
\newsavebox\figpanelbox
\newcommand\figpanel[3]{%
  \begin{subfigure}[b]{#1}%
    \centering\leavevmode\phantomcaption\label{#3}%
    \sbox\figpanelbox{\includegraphics{figures/pdf/#2.pdf}}%
    \usebox\figpanelbox\llap{\makebox[\wd\figpanelbox][l]{%
      \raisebox{\dimexpr\ht\figpanelbox-\height}{\sffamily\bfseries\footnotesize\vphantom{b}\thesubfigure}}}%
  \end{subfigure}}

\title{Skip-RoPE: understanding long-range genomic interactions using skip-wise training}
\author{Alfred Wong 
\\
Prima Mente \\
London, UK \\
\And
Qiurui Zeng \\
Prima Mente \\
San Francisco, USA \\
\And
Andrey Karailiev \\
Prima Mente \\
San Francisco, USA \\
}

\iclrfinalcopy
\begin{document}

\maketitle

\begin{abstract}
Short-read sequencing generates genomic data at scale through parallel processing of millions of DNA fragments, typically spanning hundreds of base pairs, whereas underlying regulatory interactions can span millions. Genomic language models (gLMs) often bridge the gap by training on long contiguous inputs assembled from short reads, but this incurs significant data generation and computational cost. We propose a modification of Rotary Position Embeddings (RoPE), Skip-RoPE, that encodes genomic distances between packed fragments by using their aligned genomic coordinates to skip missing bases. This biologically-informed decoupling of context window size and genomic distance lets a 100M-parameter model train to an effective context length of $1\,$Mb using 60\% fewer FLOPs than full-length training and improve distal retrieval relative to random positional encoding. Skip-RoPE also supports evaluation on discontinuous sequence inputs. We evaluate a 1 Mb model by predicting enhancer-gene interactions in a CRISPRi dataset through trained classifiers on frozen embeddings. Using Skip-RoPE, we achieve comparable results to full-context evaluation while requiring up to $2.1\times$ fewer input tokens. Apart from training and inference efficiency gains, we believe that this will enable a new class of gLMs that directly target raw short-read data.
\end{abstract}

\section{Introduction}
\label{sec:introduction}

While much focus is put on protein-coding genomic regions, which in humans is less than 2\% of the genome, roughly 93\% of disease-associated variants are non-coding~\citep{maurano2012systematic}, and are often located far from the genes they impact. Many fall in enhancers: regulatory elements that activate a target gene by looping to its promoter. The target is not always the nearest gene; only around 7\% of looping interactions connect an element to its closest transcription start site (TSS)~\citep{sanyal2012long}, and enhancer–promoter pairs can be separated by hundreds of kilobases to over a megabase~\citep{smemo2014obesity,claussnitzer2015fto}. In some cases, editing a single distal base can reverse diseased phenotype to a healthy state, and offer a pathway to therapeutic intervention~\citep{claussnitzer2015fto}.

In recent years, sequence-based deep learning models have become a popular tool for understanding DNA variants. However, genomic language models (gLMs) are assumed to learn only those regulatory dependencies that fit within their training context windows. Supervised sequence-to-activity models have extended context accordingly, from Enformer's $200\,$kb~\citep{avsec2021enformer} to AlphaGenome's $1\,$Mb at base-pair resolution~\citep{avsec2026alphagenome}. Autoregressive DNA models have done the same; HyenaDNA showed that single-nucleotide modeling at $1\,$Mb was feasible~\citep{nguyen2023hyenadna}, and Evo 2 showed that data-scaling could allow sequence models to predict non-coding pathogenic variants without fine-tuning~\citep{brixi2026evo2}.

However, the nature of genomics introduces two obstacles towards training for long context understanding. The first is data: most sequencing assays produce short reads (Illumina reads are typically only 50-300\,bp~\citep{goodwin2016coming}), and although these can be aligned to a reference and tiled into long windows, functional assays cover only a fraction of the genome, so many such windows are mostly empty. For example, ATAC-seq \citep{buenrostro2015atac} reads predominantly concentrate in candidate cis-regulatory elements, covering about 21\% of the human genome \citep{moore2026expanded}, whereas RNA-seq~\citep{mortazavi2008mapping} reads concentrate on exons, at about 3\% \citep{encode2012integrated} of the whole genome. The second is simply computational; full attention scales quadratically with sequence length~\citep{vaswani2017attention}, incurring large pretraining costs.

In this paper, we propose a modification of rotary position embeddings (RoPE)~\citep{su2024roformer}, Skip-RoPE, that lets a transformer train directly on short reads without requiring assembly into contiguous windows, while retaining the benefits of long-context training on long-range tasks.

\begin{figure}[t]
\centering
\figpanel{0.52\textwidth}{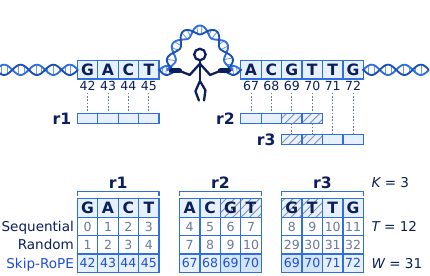}{fig:overview-reads}\hfill
\figpanel{0.46\textwidth}{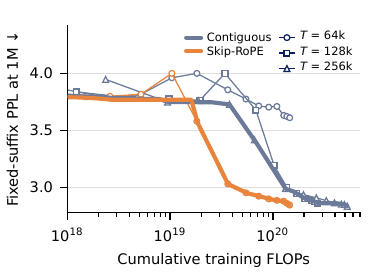}{fig:overview-flops}
\caption{
Overview of Skip-RoPE. \textbf{a}, Sequencing technologies generate data that resembles short fragments drawn from DNA. We simulate this by uniformly sampling $K$ discontinuous reads from a window of size $W$ of the human reference genome. A context window of length $T$ is constructed from these packed reads. Existing options for assigning token positions include sequential indices and random offsets between contiguous chunks. Skip-RoPE assigns genomic coordinates. \textbf{b}, The Pareto frontier for fixed-suffix perplexity at 1\,Mb of preceding context constructed against training FLOPs for Skip-RoPE (orange) at $T = 64$k, against a range of models trained on longer, contiguous sequences (gray).}
\label{fig:overview}
\end{figure}

There are 4 aspects to this paper's contributions, illustrated in Figure~\ref{fig:overview}:

\begin{enumerate}
    \item We propose Skip-RoPE, which uses aligned genomic co-ordinates to encode distance between packed fragments, decoupling context window from genomic distance.
    \item Skip-RoPE natively bridges the gap between the scale of short-read data (hundreds of base pairs) and regulatory interactions (millions).
    \item We train a 100M-parameter model using Skip-RoPE to an effective $1\,$Mb context with 60\% fewer FLOPs than full-length training.
    \item We show that using faithful genomic coordinates improves both long-context robustness and distal retrieval, relative to positional variants.
\end{enumerate}

\section{Related Work}
\label{sec:related}

In both large language models and gLMs, the need for long-range understanding has spurred new architectures and training regimes. Architecturally, many recent models replace some~\citep{lenz2025jamba, de2024griffin} or all~\citep{gu2023mamba, nguyen2023hyenadna, schiff2024caduceus, nguyen2024evo} of their attention layers with sub-quadratic alternatives to full attention. However, across architectural choices, models trained purely on short sequences often do not generalize to long ones at inference time~\citep{deletang2023neural}, so long-range understanding has necessitated context window extension following pretraining~\citep{xu2024base,shi2026intrinsicentropycontextlength}.

One well-established class of context window extension methods is Position Interpolation \citep{chen2023extendingcontextwindowlarge}, where a model that has been pretrained on a short context length is fine-tuned on longer contexts with positional indices interpolated down to the model's in-distribution range. 

Other approaches instead artificially inflate the position indices that the model is exposed to. \citet{ruoss2023randomizedpositionalencodingsboost} achieved this by sampling indices uniformly at random from a wider range; \citet{zhu2024pose} improved on this by sampling random offsets between contiguous chunks. However, they claim that the augmented positional indices do not have to align with the corresponding sequence. \citet{wu2024longcontextalignmentshort} demonstrates that combining positional offsets with structural biases, in this case instruction-tuning data, has positive effects. We extend this concept to genomic sequence modeling, which is rich in distal structure, and show that faithfully aligning position coordinates with corresponding content is important.

\section{Methodology}
\label{sec:method}

\subsection{Skip-RoPE}

A typical Transformer model ~\citep{vaswani2017attention} is trained on contiguous sequences of length $T$, with positional indices assigned to tokens in sequential order from $0$ to $T-1$. We instead train on sets of discontinuous fragments and assign positional indices according to each token's genomic coordinate. We show in Section~\ref{subsec:niah-exp} that a match to the true genomic position is important; this requires the reads to be aligned to a reference genome ~\citep{langmead2012fast}, which is already a standard step in sequencing pipelines. In the human genome, the value of this genomic coordinate can be up to 250 million~\citep{GRCh382013}.
RoPE~\citep{su2024roformer} encodes positional information by rotating two-dimensional subspaces of each query and key vector by an angle proportional to a positional coordinate, with a different frequency per subspace. Since rotations in the same plane compose, the query-key inner product depends on position only through the difference between the two tokens' coordinates. The essence of our method is that instead of passing sequential indices to RoPE, we pass genomic coordinates.

% NOTE: could cut this section if space needed
For genomic modeling, we prefer relative positional encodings~\citep{shaw2018self, su2024roformer} over absolute ones \citep{niki2025human} for several reasons. First, within non-reference genomes, insertions or deletions (indels) mean that variants shift bases away from their expected genomic coordinates, which themselves can differ between reference assemblies. Secondly, across multi-species corpora, absolute coordinates carry less meaning when evolutionary differences prohibit multi-genome alignment. Finally, since a typical human genome differs from the reference at only 4--5 million sites \citep{1000genomes2015global}, a sufficiently large gLM trained on next-token prediction could exploit absolute coordinates by indexing into a memorized reference rather than understanding the underlying genomic language. In total, we believe that not only relative distances are more robust to shifts within and across genomes, but also better reflect the underlying biology.

Putting this into practice requires only small changes to a standard decoder-only Transformer. We adopt the Qwen3 architecture~\citep{yang2025qwen3technicalreport}, with the RoPE mechanism as above, and additionally promote coordinates to int64, RoPE angles to fp64, and the output head to fp32 precision.

For fair comparison, we control model size at $100$M parameters and train on $30\,$B tokens sampled from the human genome assembly GRCh38 (hg38)~\citep{GRCh382013, schneider2017grch38}, holding out chromosomes 1, 3, and 9 for validation and reserving chromosome 11 for testing. We use AdamW with a peak learning rate of \(10^{-3}\), weight decay of 0.1, \(\beta=(0.9,0.95)\), and gradient clipping at 1.0. The learning rate follows a warmup–stable–decay schedule, with warmup over the first 5\% of updates and decay to 10\% of the peak over the final 10\%. Training comprises 14,336 updates with a global batch of 2,097,152 tokens. Fragments are retained in sampling order and independently reverse-complemented with probability 0.5.

\subsection{Dataset parameterization}
\label{subsec:data-param}

Theoretically, the context length $T$ and the genomic window $W$ from which those tokens are drawn are independent, subject to the constraint that they belong to the same chromosome or contig. $T$ determines compute cost, while $W$ determines genomic reach; contiguous training ties them together ($T = W$), whereas fragmented sampling decouples them. 

Introducing a third variable, $K$, representing the number of fragments per sequence, we define a parameterization $(T, W, K)$ of fragmented datasets. Fragments may be disjoint or overlap, as true sequenced data does at sufficient coverage. Concretely, paired-end reads from single-cell ATAC-seq correspond roughly to $(T, W, K) = (100, 1000, 2) $~\citep{buenrostro2015atac, cusanovich2015multiplex} (see Figure~\ref{fig:overview-reads}), whereas most gLMs train on data resembling $(8192, 8192, 1)$.

We study the effects of training using Skip-RoPE under different data fragmentations by sweeping over a grid of $(T, W, K)$ values. Each configuration defines a semi-synthetic dataset sampled from GRCh38,  $\mathcal{G}$, according to Algorithm~\ref{alg:twk-sampling}.

\subsection{Break point analysis}
\label{subsec:breakpoint}

\begin{figure}[t]
\centering
\figpanel{0.52\textwidth}{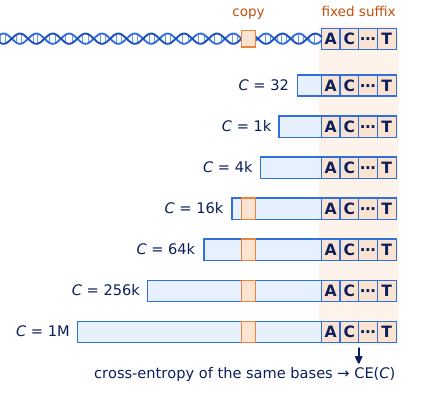}{fig:onset-suffix}\hfill
\begin{minipage}[b]{0.46\textwidth}
  \figpanel{\linewidth}{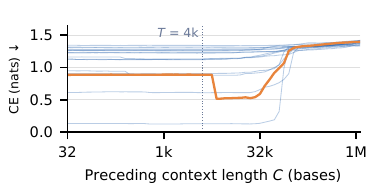}{fig:onset-sequences}\par\nointerlineskip\vspace{6pt}% STACK_GAP in make_figure2.py
  \figpanel{\linewidth}{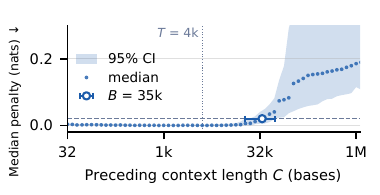}{fig:onset-fits}
\end{minipage}
\caption{Measuring the onset of long-context breakdown, $B$, for an autoregressive model — in this case, a model trained on contiguous sequences of length $T = 4$k. \textbf{a}, Fixed-suffix evaluation: $512\,$bp sequences are scored in separate forward passes with $C$ preceding bases of context (blue). Because the suffix remains constant, $\mathrm{CE}(C)$ is purely a function of added context. \textbf{b}, $\mathrm{CE}(C)$ across 16 sequences, depicting a wide range of entropies, due to some suffixes falling in repeat-rich regions. In one example (orange; hg38 chr1:149,081,056--149,081,568), CE falls by 0.37 nats around $C = 6$k, when an upstream copy of the suffix (429/512 bases identical) enters the preceding context. \textbf{c}, Median penalty with its pointwise 95\% interval over resampled sequences (band). We define $B$ as the first point beyond $C_b = 1$k for which the median penalty reaches 0.02 nats (dashed line) for two consecutive measurements.}
\label{fig:onset}
\end{figure}

Following~\citet{khandelwal2018sharp},~\citet{sun2021long} and~\citet{chevalier2023adapting}, we fix a 512\,bp suffix and run separate forward passes with increasing preceding context lengths, $C$, recording the cross-entropy (CE) over the suffix tokens only (see Figure~\ref{fig:onset-suffix}).

We evaluate all models on 16 suffix sequences drawn from held-out validation chromosomes. So that sufficient upstream context is always available, we always exclude the first 4M bases of each chromosome. Additionally, we reject suffixes with more than 1\% N content in the 4M upstream bases. We note that this introduces a selection bias against sequences that are subtelomeric, pericentromeric, and next to gaps, which tend to be rich in repeats and segmental duplications~\citep{bailey2002recent}.

Figure~\ref{fig:onset-sequences} plots $\mathrm{CE}(C)$ against $C$ for each locus. The high variance in absolute CE values largely reflects the underlying dynamic range of perplexities in genomic data; for example, repeat-rich regions are more predictable. We highlight a particular case (orange) where the suffix contains a motif that is repeated around 6\,kb upstream. As soon as the preceding context $C$ extends to include the upstream repeat, we see a sharp drop in CE loss.

Because absolute CE varies widely across sequences, we measure each locus against its own baseline, defining a per-locus penalty $P_\ell(C_k) = \mathrm{CE}_\ell(C_k) - \mathrm{CE}_\ell(C_b)$, where $\ell$ denotes the locus, $C_k$ the evaluated context length, and $C_b = 1{,}024$ bases. We take the median penalty across the 16 sequences and find the first $C_k > C_b$ where the median penalty reaches 0.02 nats for both $C_k$ and $C_{k+1}$. The onset $B$ is the context at which the median penalty reaches 0.02 nats, interpolated linearly in $\log C$ between $C_{k-1}$ and $C_k$, and indicates breakdown at long context. For this particular model, trained on contiguous sequences of length $T = 4$k, we measure $B = 35\,$kb (95\% CI 19-56\,kb; Figure~\ref{fig:onset-fits}).

\subsection{Genomic needle-in-a-haystack}
\label{subsec:niah-method}

Breakdown, $B$, defines an upper bound for the length of sequence that a model will tolerate, but does not demonstrate the usage of distal tokens. To that end, we propose an adaptation of the needle-in-a-haystack task~\citep{kamradt2023needle} to genomics: the input sequence consists of a long DNA sequence (haystack) drawn from the validation set, from which a 512\,bp subsequence (needle) is selected and copied at the end of the sequence. The first 64\,bp of the copy act as a `prompt' for the model to generate and be evaluated on the subsequent tokens.

In order to separate distal retrieval from local decoding, we measure ``copy benefit", defined as $\Delta\text{acc} = \text{acc}_{\text{intact}} - \text{acc}_{\text{shuffled}}$, where
$\text{acc}_{\text{intact}}$ is the per-token accuracy with the original upstream needle and
$\text{acc}_{\text{shuffled}}$ is the per-token accuracy when that needle is replaced by a
dinucleotide-preserving shuffle~\citep{altschul1985significance}.

\subsection{Evaluating distal interactions using non-contiguous inputs}

We use these results to obtain a model that should efficiently deliver an effective context length beyond 1 Mb. We target $1$\,Mb because most validated  enhancers act within a few hundred kilobases of their target promoters, and enhancer range is typically bounded by domains of roughly 1\,Mb~\citep{bower2025genetic, dixon2012topological}. 

\begin{wrapfigure}[16]{r}{0.5\textwidth}
\vspace{-\intextsep}
\vspace{-1.2\baselineskip}
\centering
\includegraphics{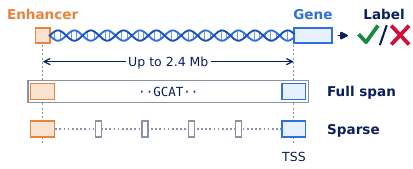}
\caption{
CRISPR interference data consists of enhancer-gene (E2G) pairs with binary labels indicating whether knocking down the enhancer has a significant effect on the gene's expression. Typically sequence models represent E2G pairs as the full span from enhancer to gene, which can reach several Mb. With Skip-RoPE, we explore sparse representations of the intervening sequence.
}
\label{fig:e2g-method}
\end{wrapfigure}

To test whether a model trained with Skip-RoPE can capture long-range regulatory relationships, we evaluate on a CRISPRi enhancer–gene (E2G) data~\citep{gschwind2026encyclopedia}. Each entry consists of a candidate enhancer, a paired gene, and a binary label: a pair is positive if CRISPRi knockdown of the enhancer significantly changes expression of the target gene, and negative otherwise (Figure~\ref{fig:e2g-method}). Performing well on this task requires combining the genomic distance between enhancer and promoter with sequence features that determine whether the enhancer is active and whether the promoter is responsive to it. Distance alone is already a strong baseline that many published gLMs struggle to beat.

\begin{figure}[t]
\centering
\figpanel{0.32\textwidth}{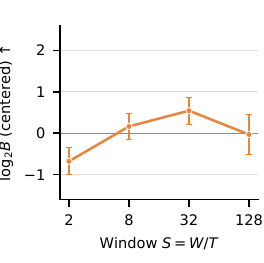}{fig:sweep-window}\hfill
\figpanel{0.32\textwidth}{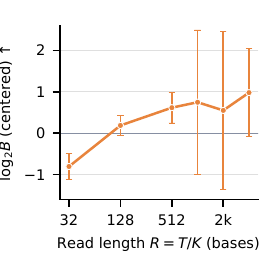}{fig:sweep-reads}\hfill
\figpanel{0.32\textwidth}{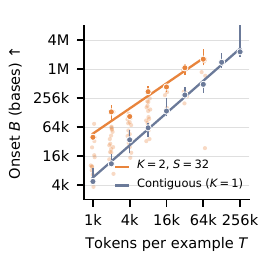}{fig:sweep-reach}
\caption{
How training data parameterization $(T, W, K)$ affects the long-context break point, $B$, across a sweep of values. \textbf{a}, Grouped by $(K, T)$, increasing genomic window sparsity $S = W/T$ increases $B$ up to a limit around $S = 32$. \textbf{b}, Grouped by $(W, T)$, increasing read length $R = T/K$ increases $B$ up to a plateau around 512-1,024\,bp. \textbf{c}, Accordingly, we observe that $K=2$, $S=32$ parameterizations consistently lie near the frontier of long-context understanding across the sweep.
}
\label{fig:sweep}
\end{figure}

Conventional sequence-based models must approach this task by ingesting the entire contiguous sequence in between the enhancer and promoter, which can span up to $2.5\,$Mb. Skip-RoPE allows us to compress the input data by partially sampling the intervening sequence. We anchor each end of the sequence with $2{,}048\,$bp windows centered around the middle of the enhancer and the gene's TSS. We then infill the gap with $N$ evenly-spaced $512\,$bp fragments, where if the gap size is less than $512\times N$, we simply pass the full span. This allows us to measure the trade-off between compression and performance. We calculate the mean-pooled embedding across the whole input sequence at the final layer and use cross-fold validation to train linear classifiers on the binary labels.

\section{Experiments}
\label{sec:experiments}

\subsection{Robustness across dataset parameterizations}
\label{subsec:breakpoint-exp}

We establish a relationship between training data characteristics, as parameterized in Section~\ref{subsec:data-param}, and the robustness of Skip-RoPE models to long-context breakdown, as defined in Section~\ref{subsec:breakpoint}. We sweep configurations of our fragment sampler (see Appendix~\ref{app:twk-sampling}) and train models with Skip-RoPE on each. For analysis, we define window sparsity $S = W/T$ and read length $R = T/K$, and observe how varying each of these parameters in isolation affects $B$ in log-space.

Figure~\ref{fig:sweep-window} shows that increasing sparsity directly increases effective context length, up to a peak $\approx 32$ times the token budget, $T$. Beyond this point, further increasing $S$ \textit{degrades} model performance at long context. The size of fragments, $R=T/K$, does matter, but in Figure~\ref{fig:sweep-reads} we see that gains beyond $R=512$ are diminishing.

We fit a power law of the form $B = nT^{\gamma}$ to the sweep results in Figure~\ref{fig:sweep-reach} (a straight line in log-log coordinates). We find $\gamma=0.90(8)$ allowing us in principle to extrapolate to even greater target context lengths than evaluated in this paper.

For further experiments, we selected the configuration with the largest validation onset \(B\) among those whose median validation CE at 1,024 bp was within 0.02 nats of the best configuration. This yielded \(T=65,536,\ W=2,097,152,\ K=2\).

\subsection{Positional Encoding Scheme Comparison}
\label{subsec:niah-exp}

\begin{table}[t]
  \centering
  \small
  \caption{Long-input robustness of positional encoding variants. All models use $T=65{,}536$, $W=2{,}097{,}152$, and $K=2$. We evaluate the same 16 validation loci on the 69-context paper grid, through 4,194,304 bases. $B$ is the interpolated onset of a 0.02-nat median suffix-CE penalty relative to 1,024 bases, sustained for two consecutive grid contexts. The intervals use 1,000 whole-locus bootstrap draws of the first crossing, and describe locus sampling, not training-seed variation.}
  \label{tab:variant-b}
  \begin{tabular}{lrr}
    \toprule
    Model & $B$ (kb) & First-crossing 95\% interval (kb) \\
    \midrule
    \rowcolor{skiprope} Skip-RoPE & 1,682 & [1,246, 2,793] \\
    Random & 620 & [431, 800] \\
    Sequential & 281 & [169, 366] \\
    \bottomrule
  \end{tabular}
\end{table}

To demonstrate the importance of faithful genomic co-ordinates, in Table~\ref{tab:variant-b} we show the long-context robustness of Skip-RoPE, Random, and Sequential positional encoding schemes, using the same methodology as in Section~\ref{subsec:breakpoint}. We find that Skip-RoPE maintains performance at context lengths roughly $3\times$ and $6\times$ greater than Random and Sequential encoding, respectively.

\begin{figure}[t]
\centering
\resizebox{\linewidth}{!}{%
  \figpanel{0.3\textwidth}{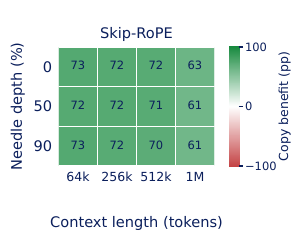}{fig:niah-benefit}\hspace{1em}%
  \figpanel{0.83\textwidth}{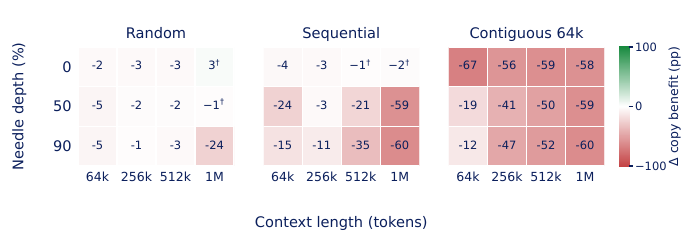}{fig:niah-benefit-deltas}%
}
\caption{
{Copy benefit across context lengths and needle depths. In each heatmap, the
x-axis is context length in tokens and the y-axis is needle depth as a percentage of the
context. \textbf{a}, Copy benefit of Skip-RoPE in percentage points (pp). \textbf{b},
Difference in copy benefit between each variant (Random, Sequential and Contiguous 64k) and
Skip-RoPE (variant $-$ Skip-RoPE). Cell annotations report the corresponding values. $^\dagger$ marks differences whose 95\% confidence interval includes 0.}
}
\label{fig:niah}
\end{figure}

Further, we compare our models on our NIAH task, defined in Section~\ref{subsec:niah-method}. In Figure~\ref{fig:niah} we see that a model trained using Skip-RoPE supports long-context retrieval up to 1\,Mb, whereas Random and Sequential encoding schemes show degradation at longer context lengths; in line with the breakdowns seen in Table~\ref{tab:variant-b}. In particular, we note that Random encoding underperforms Skip-RoPE, and that with deep retrieval at 1\,Mb the difference in performance increases.

\subsection{Genomic Benchmark Evaluation}
\label{subsec:gen-bench}
\begin{table*}[p]
\centering\scriptsize
\definecolor{paperSkipRoPE}{RGB}{228,235,248}
\setlength{\tabcolsep}{3pt}
\setlength{\aboverulesep}{0pt}\setlength{\belowrulesep}{0pt}
\caption{Fine-tuning results on the revised Nucleotide Transformer benchmark; Baselines are from the official leaderboard~\cite{instadeep2024ntbenchmark}. Matthews Correlation Coefficient (MCC) (\%) is reported. Training variants are compared in Appendix Table~\ref{tab:theta2e9-1-variants}. Our models report mean $\pm$ and sample SD over three training seeds. Best in \textbf{bold}, second best \underline{underlined}.}
\label{tab:nt-finetune}
\resizebox{\textwidth}{!}{\begin{tabular}{lrrrrrrrrr>{\columncolor{paperSkipRoPE}}r}
\toprule
 & \multicolumn{4}{c}{NTv2} & DNA- & En- & \multicolumn{2}{c}{HyenaDNA} & BP- & Skip-RoPE \\
\cmidrule(lr){2-5}\cmidrule(lr){8-9}
Task & \multicolumn{1}{c}{50M} & \multicolumn{1}{c}{100M} & \multicolumn{1}{c}{250M} & \multicolumn{1}{c}{500M} & \multicolumn{1}{c}{BERT-2} & \multicolumn{1}{c}{former} & \multicolumn{1}{c}{1 kb} & \multicolumn{1}{c}{32 kb} & \multicolumn{1}{c}{Net} & \multicolumn{1}{>{\columncolor{paperSkipRoPE}}c}{100M} \\
\midrule
H2AFZ & 50.1 & 49.2 & \underline{51.3} & 49.3 & 49.0 & \textbf{52.2} & 45.5 & 46.7 & 47.3 & $50.1 \pm 0.3$ \\
H3K27ac & 48.3 & 48.7 & \underline{49.7} & 49.2 & 49.1 & \textbf{52.0} & 42.3 & 42.1 & 29.6 & $49.6 \pm 1.1$ \\
H3K27me3 & 59.5 & 59.5 & 60.0 & \textbf{61.3} & 59.9 & 55.2 & 54.1 & 55.0 & 54.3 & $\underline{60.3} \pm 0.2$ \\
H3K36me3 & 60.7 & 61.7 & 63.6 & \textbf{64.2} & \underline{63.7} & 56.7 & 54.3 & 55.3 & 54.8 & $61.2 \pm 0.7$ \\
H3K4me1 & 47.8 & 48.5 & 49.1 & \underline{49.7} & 49.0 & \textbf{50.4} & 43.0 & 42.3 & 43.6 & $48.7 \pm 0.5$ \\
H3K4me2 & 54.9 & 55.1 & \underline{57.0} & 56.4 & 55.8 & \textbf{62.6} & 52.1 & 51.5 & 42.7 & $55.6 \pm 0.7$ \\
H3K4me3 & 62.7 & 63.3 & \underline{64.0} & 63.6 & \textbf{64.6} & 63.5 & 59.6 & 60.3 & 44.5 & $62.5 \pm 0.6$ \\
H3K9ac & 53.8 & 53.8 & \underline{56.5} & 53.9 & 56.4 & \textbf{59.3} & 48.4 & 48.7 & 33.6 & $53.8 \pm 0.9$ \\
H3K9me3 & 43.0 & 44.5 & 46.7 & \underline{47.5} & 44.3 & 45.3 & 37.5 & 41.9 & 29.8 & $\mathbf{49.2} \pm 1.4$ \\
H4K20me1 & 63.7 & 64.8 & 65.2 & \textbf{65.8} & \underline{65.5} & 60.6 & 58.0 & 59.0 & 53.1 & $65.4 \pm 1.3$ \\
\midrule
Enhancers & 51.1 & 50.7 & \underline{52.5} & 52.4 & 51.7 & \textbf{61.4} & 47.5 & 47.6 & 48.8 & $51.8 \pm 0.9$ \\
Enhancer types & 45.9 & 46.5 & 49.2 & \underline{49.8} & 47.6 & \textbf{57.3} & 44.1 & 44.5 & 44.9 & $48.0 \pm 0.6$ \\
Promoter all & 73.1 & 75.3 & \underline{77.4} & \textbf{77.8} & 75.4 & 74.5 & 69.3 & 69.8 & 69.6 & $72.2 \pm 0.6$ \\
Promoter no-TATA & 75.6 & 76.6 & \textbf{78.5} & \underline{77.4} & 76.9 & 76.3 & 72.3 & 72.9 & 71.7 & $74.2 \pm 0.4$ \\
Promoter TATA & 74.7 & 82.6 & 87.0 & \underline{87.8} & 78.4 & 79.3 & 64.8 & 66.6 & 84.8 & $\mathbf{91.5} \pm 0.0$ \\
\midrule
Splice acceptors & 92.2 & \underline{94.7} & \textbf{95.0} & 94.4 & 83.7 & 74.9 & 81.5 & 80.8 & 85.9 & $91.6 \pm 4.7$ \\
Splice all & 92.8 & 96.0 & \underline{96.5} & \textbf{96.7} & 85.5 & 73.9 & 85.4 & 90.7 & 79.3 & $95.6 \pm 0.6$ \\
Splice donors & 91.5 & 94.7 & \textbf{96.7} & 96.0 & 86.1 & 78.0 & 94.3 & 91.5 & 92.0 & $\underline{96.4} \pm 0.5$ \\
\midrule
Mean & 63.4 & 64.8 & \textbf{66.4} & \underline{66.3} & 63.5 & 63.0 & 58.6 & 59.3 & 56.1 & $65.4 \pm 0.4$ \\
\bottomrule\end{tabular}}
\end{table*}

We compare our 100M-parameter Skip-RoPE model, pretrained on 30B tokens sampled from hg38, against other gLMs on two common genomic benchmarks: (i) the revised Nucleotide Transformer (NT) benchmark~\citep{dallatorre2025nucleotide}, which uses short sequences, and (ii) the Genomics Long-Range Benchmark (LRB)~\citep{trop2024genomics}, designed to test long-range understanding.

\textbf{The NT benchmark} consists of 18 classification tasks that test a model's ability to identify regulatory features, including promoters, enhancers, and splice sites, as well as histone modifications. For model evaluation and comparison to results in~\citet{dallatorre2025nucleotide}, we fine-tune our model on each task with ten-fold cross-validation, reporting the median test Matthews correlation coefficient (MCC) across folds\footnote{We fine-tune using low-rank adaptation~\citep{hu2022lora} of rank 8 on the attention QKV and output projections of all blocks, alongside training a linear classifier on mean-pooled final-layer embeddings. We use a learning rate of $3\times10^{-4}$ for the adapters and $10^{-3}$ for the classifier on all tasks.}. Despite its small pretraining dataset and size, our Skip-RoPE model ranks third by mean MCC, behind only the 250M- and 500M-parameter NT-v2 models (Table~\ref{tab:nt-finetune}).

\begin{table*}[p]
\centering\scriptsize
\definecolor{paperSkipRoPE}{RGB}{228,235,248}
\setlength{\tabcolsep}{3pt}
\setlength{\aboverulesep}{0pt}\setlength{\belowrulesep}{0pt}
\caption{Results on the Genomics Long-Range Benchmark. Baselines are from~\cite{trop2024genomics}, fine-tuned on each task; our models use LoRA fine-tuning (Skip-RoPE shaded). Average rank is taken over the tasks each model reports, with average ranks for ties. Our LoRA results use one training seed. Best in \textbf{bold}, second best \underline{underlined}.}
\label{tab:lrb}
\resizebox{\textwidth}{!}{\begin{tabular}{lrrrrrrr>{\columncolor{paperSkipRoPE}}r}
\toprule
 & \multicolumn{7}{c}{Fine-tuned baselines} & LoRA \\
\cmidrule(lr){2-8}\cmidrule(lr){9-9}
 & \multicolumn{2}{c}{DNABERT} & \multicolumn{2}{c}{NTv2 500M} & \multicolumn{2}{c}{HyenaDNA} & Caduceus & Skip- \\
\cmidrule(lr){2-3}\cmidrule(lr){4-5}\cmidrule(lr){6-7}
Task (metric) & \multicolumn{1}{c}{2} & \multicolumn{1}{c}{S} & \multicolumn{1}{c}{12 kb} & \multicolumn{1}{c}{96 kb} & \multicolumn{1}{c}{32 kb} & \multicolumn{1}{c}{160 kb} & \multicolumn{1}{c}{131 kb} & \multicolumn{1}{>{\columncolor{paperSkipRoPE}}c}{RoPE} \\
\midrule
Causal eQTL (AUROC) & 0.720 & \underline{0.730} & 0.720 & \textbf{0.740} & 0.720 & 0.710 & 0.680 & $ 0.724 $ \\
ClinVar (AUROC) & 0.740 & 0.730 & \textbf{0.780} & 0.750 & 0.660 & 0.560 & -- & $ \underline{0.753} $ \\
Bulk RNA ($R^2$) & 0.510 & 0.520 & \textbf{0.600} & 0.560 & 0.410 & 0.460 & 0.520 & $ \underline{0.590} $ \\
CAGE ($R^2$) & -- & -- & \textbf{0.390} & \underline{0.360} & 0.220 & 0.190 & -- & $ 0.348 $ \\
Promoter (AUPRC) & 0.710 & 0.750 & \textbf{0.790} & \underline{0.780} & 0.560 & 0.670 & 0.750 & $ 0.729 $ \\
Enhancer (AUROC) & 0.810 & \underline{0.830} & 0.820 & 0.820 & 0.730 & 0.740 & -- & $ \mathbf{0.831} $ \\
Histone (AUPRC) & 0.240 & 0.330 & \textbf{0.380} & \textbf{0.380} & 0.220 & 0.250 & -- & $ \underline{0.348} $ \\
Accessibility (AUPRC) & 0.150 & \underline{0.160} & \textbf{0.300} & \textbf{0.300} & 0.084 & 0.110 & -- & $ 0.120 $ \\
\midrule
Average rank ($\downarrow$) & 5.14 & 3.43 & \textbf{1.94} & \underline{2.19} & 6.50 & 6.25 & 5.33 & 3.00 \\
\bottomrule\end{tabular}}
\end{table*}
\textbf{The Long-Range Benchmark} comprises 9 tasks across 4 categories: variant effect prediction, gene expression prediction, chromatin feature identification, and regulatory element detection. We drop OMIM, as it only supports zero-shot evaluation and models perform at chance. The LRB dataloader allows for arbitrary length input sequences around the locus of interest. To evaluate our model, we use the dataloader-defined defaults: $100\,$kb for all tasks except CAGE prediction, which uses $114{,}688\,$bp. Results are shown in Table~\ref{tab:lrb}, and the Skip-RoPE model has an average rank of 3.00.

\begin{wraptable}[17]{r}{0.4\textwidth}
  \vspace{-2.4\intextsep}
  \caption{AUPRC on DNALongBench enhancer--gene prediction. Skip-RoPE reports mean $\pm$ SD
  over three seeds.}
  \label{tab:etgp}
  \centering
  \setlength{\tabcolsep}{4pt}
  \begin{tabular}{lc}
\toprule
Model & \multicolumn{1}{c}{AUPRC} \\
\midrule
Random & 0.037 \\
Distance & 0.431 \\
ABC & 0.407 \\
DNAChunker & 0.468 \\
Caduceus-Ph & 0.441 \\
HyenaDNA & 0.249 \\
NTv3-100M & 0.440 \\
GeneZip-70M & 0.375 \\
GeneZip-Regulome & \underline{0.505} \\
\rowcolor{skiprope}Skip-RoPE & $\mathbf{0.552} \pm 0.011$ \\
\bottomrule\end{tabular}
\end{wraptable}

\subsection{Enhancer-gene pair classification}

We also tested on the enhancer-gene pair prediction benchmarks. In our results, we found that our model outperforms TSS-enhancer distance-based baselines in every group, stratified by enhancer-gene distance (Table~\ref{tab:re2g}). AlphaGenome remains the strongest, which is expected: it is trained end-to-end on multi-omic tracks (e.g., gene expression, chromatin accessibility, and 3D genome contacts) over 1 Mb windows, whereas our model is trained on sequences alone. For a fairer comparison against other sequence-only models, we evaluate on the DNALongBench enhancer–gene benchmark ~\citep{cheng2025dnalongbench}, where our model outperforms most existing sequence models (Table ~\ref{tab:etgp}).

\begin{wrapfigure}[20]{r}{0.5\textwidth}
\vspace{-\intextsep}
\vspace{-1\baselineskip}
\centering
\includegraphics{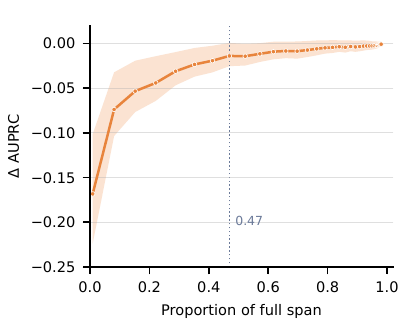}
\caption{Comparison of sparse and full span input evaluation on the rE2G task. We plot $\Delta\textrm{AUPRC}= \textrm{AUPRC}\left(\textrm{sparse}\right)-\textrm{AUPRC}\left(\textrm{full}\right)$ against the mean compression ratio, defined as the reciprocal of the mean $T(\textrm{full})/T(\textrm{sparse})$. Our results show sparse matches the full span performance at a compression of 0.47.}
\label{fig:infill}
\end{wrapfigure}

We explore the effects of passing sparse inputs instead of the full span from enhancer to gene. Figure~\ref{fig:infill} plots the change in performance compared to the full span input as we increase sparsity, up to the extreme where the input is only the two 2,048\,bp anchors centered around the enhancer and TSS. We see that the model is able to maintain comparable performance, within noise bands, on up to $2.1\times$ shorter inputs.

\begin{table*}
\centering\scriptsize
\definecolor{paperSkipRoPE}{RGB}{228,235,248}
\setlength{\tabcolsep}{3pt}
\setlength{\aboverulesep}{0pt}\setlength{\belowrulesep}{0pt}
\caption{AUPRC on the ENCODE-rE2G K562 CRISPRi benchmark, stratified by enhancer--TSS distance. Our models use linear probes on final-layer frozen embeddings, fitted on five folds. Sparse inputs contain two 2,048 bp anchors and 448 fragments of 512 bp. Chance is the positive fraction. Our models report mean $\pm$ sample SD over 3 training seeds. Best in \textbf{bold}, second best \underline{underlined}.}
\label{tab:re2g}
\resizebox{\textwidth}{!}{\begin{tabular}{lrrrr>{\columncolor{paperSkipRoPE}}r>{\columncolor{paperSkipRoPE}}r}
\toprule
 & & & \multicolumn{2}{c}{Zero-shot} & \multicolumn{2}{>{\columncolor{paperSkipRoPE}}c}{Skip-RoPE 100M} \\
\cmidrule(lr){4-5}\cmidrule(lr){6-7}
Distance bin & \multicolumn{1}{c}{Chance} & \multicolumn{1}{c}{Distance} & \multicolumn{1}{c}{AlphaGenome} & \multicolumn{1}{c}{Borzoi} & \multicolumn{1}{>{\columncolor{paperSkipRoPE}}c}{Full span} & \multicolumn{1}{>{\columncolor{paperSkipRoPE}}c}{Sparse} \\
\midrule
All & 0.045 & 0.412 & \textbf{0.749} & \underline{0.670} & $0.508 \pm 0.031$ & $0.479 \pm 0.013$ \\
\midrule
$<10$ kb & 0.593 & 0.706 & \textbf{0.909} & \underline{0.880} & $0.764 \pm 0.054$ & $0.726 \pm 0.024$ \\
10--100 kb & 0.161 & 0.271 & \textbf{0.779} & \underline{0.690} & $0.475 \pm 0.021$ & $0.477 \pm 0.016$ \\
0.1--2.5 Mb & 0.010 & 0.035 & \textbf{0.347} & \underline{0.240} & $0.073 \pm 0.009$ & $0.072 \pm 0.016$ \\
\bottomrule\end{tabular}}
\end{table*}

\newpage
\section{Discussion}
\label{sec:discussion}

In this section, we discuss the results of our experiments and evaluate the relative advantages and disadvantages of Skip-RoPE. Our contributions divide naturally into two parts: firstly, an efficient recipe for pretraining long-context gLMs; and how this transfers to biological understanding. We also assess the limitations of this paper, and finish by discussing future work.

\subsection{Pretraining models with Skip-RoPE \& Compute Efficiency}

To investigate the ability of Skip-RoPE to train models with long context understanding, we created semi-synthetic, fragmented datasets subsampled from the human genome. We demonstrated the ability to train models with $1\,$Mb understanding using a training context length of only $64\,$kb, but found that performance degrades at the extremes of either high data sparsity over the genome, or very low fragment size.

This is an informative result for constructing large-scale corpora: while performance remains robust in the $50-300\,$bp range of Illumina sequencing read lengths, we observe small improvements up to the $512-1024\,$bp range, suggesting that it may be worth investing resources into read stitching or sourcing data from alternative sources which provide longer reads; for example, Oxford Nanopore sequencing routinely produces reads of in the $10-100\,$kb~\citep{jain2018nanopore}.

\begin{wrapfigure}[18]{r}{0.5\textwidth}
\vspace{-\intextsep}
\vspace{-2\baselineskip}
\centering
\includegraphics{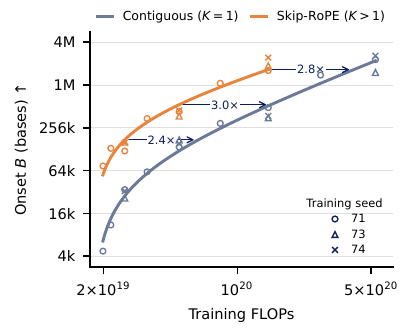}
\caption{Skip-RoPE requires \(2.4\)–\(3.0\times\) fewer training FLOPs than contiguous training at matched long-range robustness, measured by onset \(B\). Savings are estimated from fitted curves, with three training seeds at selected geometries}
\label{fig:compute}
\end{wrapfigure}

Crucially, we found that Skip-RoPE consistently enables model understanding at context lengths $32\times$ greater than those trained on. Compared to full-context training, this allows us to achieve equivalent context length models at $2.4-3.0\times$ fewer FLOPs (see Figure~\ref{fig:compute}).

\subsection{Performance on Genomics Benchmarks \& Enhancer-Gene Classification}

We further demonstrate that training on short-read-like data using Skip-RoPE is sufficient 
for the model to understand distal relationships between regulatory elements, as evidenced by its performance on the CRISPR enhancer–gene dataset. Our 100M-parameter model consistently outperforms the distance-only baseline across all enhancer–gene pairs when stratified by enhancer–gene distance (Table~\ref{tab:re2g}), and also outperforms several sequence-based models (Table~\ref{tab:etgp}).
\\
\subsection{Limitations \& Future Work}

Skip-RoPE's strong performance on long contiguous sequences did not transfer seamlessly to long-range inputs represented as fragmented sequences: replacing full span inputs with enhancer–gene-anchored windows in the ENCODE rE2G task sharply degraded performance in long-range bins. We attribute this to pretraining, where the observed gaps between fragments were on average far shorter than the maximum span, so the model rarely saw the longest distances it was later asked to handle. Sparse infilling of the gap recovers much of this loss, but a mismatch between pretraining and downstream input structure remains. Finally, context extrapolation is bounded by chromosome size, since genomic coordinates do not extend across chromosomes; and it cannot capture the small number of important inter-chromosomal interactions.

We see considerable promise for Skip-RoPE in future applications. First, because its position encoding is relative, Skip-RoPE extends naturally to multi-genome and multi-species datasets. It can be combined with context-extension fine-tuning to further reduce the context length required during pretraining, and because it is agnostic to the underlying Transformer architecture, it can be applied in hybrid-attention or masked language modeling settings. Second, it opens up a broad range of biological applications. The most compelling opportunity is training directly on raw sequence data paired with readouts from functional assays, such as ATAC-seq for chromatin accessibility or RNA-seq for gene expression. Finally, we believe Skip-RoPE is applicable to other settings with data that can be aligned to a shared axis; specifically, we believe it has great promise for time-series data, which can also be irregularly sampled~\citep{shukla2020survey} similar to short-read biological data. In summary, we expect Skip-RoPE to slot flexibly into both gLMs and beyond across these settings.

\section{Conclusion}
\label{sec:conclusion}

Although Skip-RoPE is a simple adjustment to RoPE, it solves a fundamental problem in genomic language modeling with an attention-native solution. We demonstrate its efficacy in the simplest case — training a small model on data sampled from the human reference genome. From our experiments, we derive recommendations for constructing data corpora, show the value of faithful genomic co-ordinates, demonstrate $2.4-3.0\times$ savings in training compute, explore a performance-matched 53\% compaction of test-time sequences, and achieve competitive benchmark results against purpose-trained models, despite only intending for our models to be trained as proof-of-concept.

\subsection*{AI use statement}

In this work, we used generative AI tools to provide feedback on research methodology and experiments, refine hypotheses, to implement parts of our method, and to support qualitative data analysis. We have not used generative AI tools to generate synthetic datasets, develop theoretical models, assist in any mathematical formulation or proof construction, or provide translation.

Additionally, we used generative AI tools to draft parts of the paper, create scientific figures, identify relevant literature and format references, and create code. 

All AI-assisted work has been reviewed: references have been checked against original records, AI-drafted text greatly revised by authors, and all generated code was checked by at least two authors. The research ideas themselves are our own and were not generated by AI, and all final result interpretation was carried out by the authors. We take responsibility for the final content of this work, including text, claims or artifacts produced with the aid of generative AI.

\subsection*{Reproducibility statement}

All datasets used for pretraining, fine-tuning, and evaluation are publicly available. Details for downloading, processing, and sampling our data are provided in Appendix~\ref{app:data-processing}.

\subsubsection*{Author Contributions}
A.W. and A.K. conceived the research idea. A.W. developed the method and conducted the experiments. Q.Z. proposed the biologically motivated evaluation. All authors contributed to interpreting the results and drafting the manuscript. A.K. supervised the project.

\subsubsection*{Acknowledgments}
The authors thank Pooja Kathail, Jake Schmidt, and three double-blind reviewers for providing valuable feedback on the initial manuscript; Pouya Niki, Hannah Madan, and Ravi Solanki for their senior leadership of Prima Mente; and Nebius for providing the compute required for the experimentation.

\bibliography{iclr2027_conference}
\bibliographystyle{iclr2027_conference}

\appendix

\section{Data Processing}
\label{app:data-processing}

\paragraph{Pretraining.}
\label{app:training-data}
GRCh38 chromosomes 1-22 \citep{schneider2017grch38} from UCSC \citep{casper2026ucsc}, converted from FASTA files and stored as per-chromosome uint8 memory maps. We hold out chr1, chr3 and chr9 for validation and chr11 as a sealed test set.

\paragraph{ENCODE-rE2G.}
\label{app:re2g-data}
K562 CRISPRi element--gene pairs from \citet{gschwind2026encyclopedia} (\texttt{EngreitzLab/CRISPR\_comparison} v1.0.0). All 10{,}356 pairs match the rE2G feature table (\texttt{karbalayghareh/ENCODE-E2G}, \texttt{7b4a653}) with no label disagreements. TSS coordinates are the rE2G curated promoter midpoints. To match AlphaGenome's release \citep{avsec2026alphagenome}, we drop three negatives whose genes are absent from GENCODE v46, leaving 10{,}353 pairs (471 positives). We keep the original five folds and purge each fold's training set of test genes and of sequences overlapping test windows. Sequences come from the pretraining hg38 release plus chrX (MD5-checked), used only for evaluation. This is a standard approach in genomic language modeling.

\paragraph{DNALongBench ETGP.}
\label{app:dnalongbench-data}
The benchmark's \texttt{CRISPRi\_EPI\_K562\_hg19.data.tab}, blacklist and bundled \texttt{hg19.fa.gz} from Harvard Dataverse \citep{cheng2025dnalongbench}. The \texttt{.tab} must be fetched with \texttt{format=original} to get the published checksum. We use the published train/validation/test split unchanged.

\paragraph{Nucleotide Transformer (revised).}
\label{app:nt-data}
All 18 tasks of \texttt{nucleotide\_\allowbreak transformer\_\allowbreak downstream\_\allowbreak tasks\_\allowbreak revised} (Hugging Face revision \texttt{851f994}). The published test split (chr20, chr21) is unchanged. Training rows form ten chromosome- and sequence-grouped folds. We report the median test MCC over the ten fold models. 

\paragraph{Genomics Long-Range Benchmark.}
\label{app:lrb-data}
8 tasks, excluding zero-shot-only OMIM, of \texttt{genomics-long-range-benchmark}, built with InstaDeep's loader at revision \texttt{b56f68e}. We use its data, sequence lengths (100\,kb; 114{,}688\,bp for CAGE) and filtering unchanged, and the UCSC genomes it downloads match UCSC's MD5 checksums. The test split is unchanged. For validation, chr6 and chr7 are held out of training, except for CAGE, which uses the loader's validation split. 

\section{Semi-synthetic data sampling}
\label{app:twk-sampling}

We simulate the DNA cut-sequencing process by defining the following Algorithm for sampling fragments of length $R = T/K$ uniformly at random from a genome $\mathcal{G}$. By default, the fragments are left unordered and may overlap, since they are drawn with replacement.

\begin{algorithm}[h]
\caption{$(T, W, K)$-parameterized dataset sampling}
\label{alg:twk-sampling}
\begin{algorithmic}[1]
\Require Genome $\mathcal{G}$; token budget $T$; window $W$;
  fragment count $K$ s.t. $K \mid T$, $1 \le T/K \le W$
\Ensure Tokens $x$ and positions $\pi$, both of length $T$
\State $R \gets T/K$ \Comment{fixed read length}
\State Draw a window $[w, w + W)$ uniformly from all placements inside $\mathcal{G}$
\For{$k = 1, \dots, K$}
  \State $o_k \sim \mathcal{U}\{0, \dots, W - R\}$ \Comment{independent; fragments may overlap}
  \State $F_k \gets [w + o_k,\; w + o_k + R)$
\EndFor
\State $x \gets \operatorname{seq}(F_1) \,\Vert\, \cdots \,\Vert\, \operatorname{seq}(F_K)$ \Comment{tokens, unsorted}
\State $\pi \gets \operatorname{coords}(F_1) \,\Vert\, \cdots \,\Vert\, \operatorname{coords}(F_K)$ \Comment{genomic coordinates}
\State \Return $(x, \pi)$
\end{algorithmic}
\end{algorithm}

\section{Baseline Protocols and Provenance}
\label{app:baseline-provenance}

\textbf{LRB fine-tuning}. We evaluated Skip-RoPE and the compute-matched contiguous baseline on all eight supervised LRB tasks using the published loader and test splits. Both models used identical attention-only LoRA adaptation (rank 8, \(\alpha=16\)), a linear prediction head, AdamW with learning rate \(10^{-3}\), and batch size 8. Training comprised one pass over 16,000 examples for variant tasks, 20,000 for bulk RNA, and 32,000 for other tasks. Checkpoints were selected on 1,000 validation examples using AUROC for classification or Pearson correlation for regression. We used central 200\,bp readouts on both strands, except for CAGE’s per-bin predictions. Results use one pretraining seed and one fine-tuning seed.

Published LRB DNA-model baselines instead use full-parameter fine-tuning with MLP heads, batch size 64, task-specific learning rates and epoch budgets, and checkpoint selection by validation loss across 5 splits/seeds \citep{trop2024genomics}. Their variant and bulk-RNA pooling windows also differ; for example, Enformer uses a frozen backbone. Thus, external results provide benchmark context rather than a matched adaptation comparison.

\textbf{DNALongBench ETGP.} ABC (AUPRC 0.407) and HyenaDNA (0.249) are taken from Table~3 of \citet{cheng2025dnalongbench}, where ABC is an expert score and HyenaDNA is fine-tuned. DNAChunker (0.468) and Caduceus-Ph (0.441) are read from Fig.~2 of \citet{kim2026dnachunker}, which evaluates frozen backbones with linear probes. NTv3-100M (0.440) and GeneZip-70M (0.375) are taken from Table~6 of \citet{zhao2026genezip}; GeneZip-Regulome (0.505, rounded from 0.5049) is reported in its regional-prior comparison in Appendix~E.1. Both GeneZip v4 variants are fine-tuned with the compression frontend frozen, using mean-pooled representations and a trained classification head. These external baseline scores were transcribed from the publications, not obtained through reruns by us. The signed distance-only baseline and Skip-RoPE result were computed by us on the published split. Random is the positive rate.

\section{Distal retrieval intact and shuffled needle results}

Fig.~\ref{fig:niah} reports the copy benefit (intact - shuffled). Here, we report the intact and shuffled values for reference.

\begin{figure}[h]
\centering
\setkeys{Gin}{width=\linewidth}
\figpanel{\textwidth}{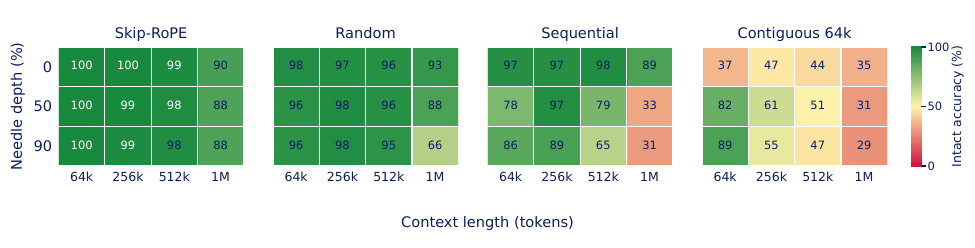}{fig:niah-intact}
\figpanel{\textwidth}{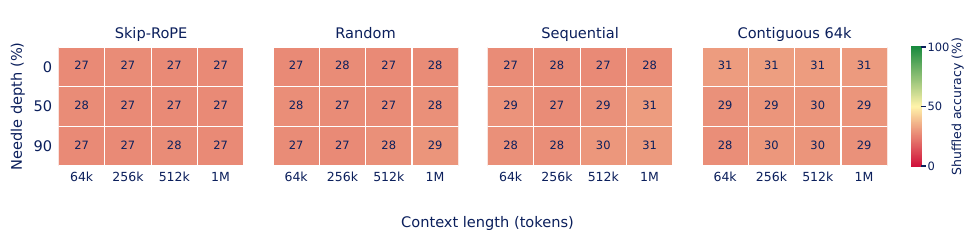}{fig:niah-shuffled}
\caption{{Needle-in-a-haystack accuracy on intact and shuffled needles across context lengths and needle depths. In each heatmap, the x-axis denotes context length in tokens, and the y-axis denotes needle depth as a percentage of the context. \textbf{a}, Accuracy (\%) on intact needles for Skip-RoPE and each variant (Random, Sequential, and Contiguous 64k). \textbf{b}, Accuracy (\%) on shuffled needles for the same models. Cell annotations report the corresponding values.}}
\label{fig:niah-appendix}
\end{figure}

\section{Variant comparisons}

\begin{table*}[p]
\centering\small
\definecolor{paperSkipRoPE}{RGB}{228,235,248}
\setlength{\tabcolsep}{3pt}
\setlength{\aboverulesep}{0pt}\setlength{\belowrulesep}{0pt}
\caption{Fine-tuning results for training variants on the revised Nucleotide Transformer benchmark: MCC (\%). Random denotes PoSE-style training. Average rank uses the 18 tasks, excluding Mean, with average ranks for ties. Our results are mean $\pm$ sample SD over three training seeds; $\dagger$ denotes one seed. Best in \textbf{bold}, second best \underline{underlined}.}
\label{tab:theta2e9-1-variants}
\begin{tabular}{l>{\columncolor{paperSkipRoPE}}rrrr}
\toprule
 & \multicolumn{4}{c}{Training variants (100M)} \\
\cmidrule(lr){2-5}
Task & \multicolumn{1}{>{\columncolor{paperSkipRoPE}}c}{Skip-RoPE} & \multicolumn{1}{c}{Contiguous 64k} & \multicolumn{1}{c}{Random} & \multicolumn{1}{c}{Sequential} \\
\midrule
H2AFZ & $\underline{50.1} \pm 0.3$ & $\underline{50.1} \pm 0.2$ & $\mathbf{50.4} \pm 0.3$ & $50.0^{\dagger}$ \\
H3K27ac & $\mathbf{49.6} \pm 1.1$ & $\underline{49.2} \pm 0.7$ & $48.7 \pm 1.1$ & $48.4^{\dagger}$ \\
H3K27me3 & $\underline{60.3} \pm 0.2$ & $60.2 \pm 0.6$ & $60.0 \pm 0.4$ & $\mathbf{61.1}^{\dagger}$ \\
H3K36me3 & $61.2 \pm 0.7$ & $60.4 \pm 1.0$ & $\mathbf{61.5} \pm 0.3$ & $\underline{61.3}^{\dagger}$ \\
H3K4me1 & $\underline{48.7} \pm 0.5$ & $\mathbf{48.8} \pm 0.4$ & $\mathbf{48.8} \pm 0.5$ & $\mathbf{48.8}^{\dagger}$ \\
H3K4me2 & $55.6 \pm 0.7$ & $\underline{55.9} \pm 0.7$ & $\mathbf{56.2} \pm 0.4$ & $\underline{55.9}^{\dagger}$ \\
H3K4me3 & $62.5 \pm 0.6$ & $61.1 \pm 0.7$ & $\mathbf{63.0} \pm 0.8$ & $\underline{62.7}^{\dagger}$ \\
H3K9ac & $\mathbf{53.8} \pm 0.9$ & $52.4 \pm 1.2$ & $52.1 \pm 0.5$ & $\underline{53.7}^{\dagger}$ \\
H3K9me3 & $\mathbf{49.2} \pm 1.4$ & $\underline{48.8} \pm 0.8$ & $48.6 \pm 0.3$ & $47.2^{\dagger}$ \\
H4K20me1 & $65.4 \pm 1.3$ & $\mathbf{65.8} \pm 0.2$ & $\underline{65.5} \pm 0.1$ & $64.8^{\dagger}$ \\
\midrule
Enhancers & $51.8 \pm 0.9$ & $\underline{51.9} \pm 0.3$ & $51.7 \pm 0.7$ & $\mathbf{52.7}^{\dagger}$ \\
Enhancer types & $\underline{48.0} \pm 0.6$ & $47.9 \pm 0.2$ & $\underline{48.0} \pm 0.6$ & $\mathbf{48.3}^{\dagger}$ \\
Promoter all & $\underline{72.2} \pm 0.6$ & $\mathbf{72.4} \pm 0.3$ & $\underline{72.2} \pm 0.3$ & $71.8^{\dagger}$ \\
Promoter no-TATA & $74.2 \pm 0.4$ & $\underline{74.6} \pm 0.9$ & $\mathbf{74.9} \pm 0.4$ & $74.5^{\dagger}$ \\
Promoter TATA & $\underline{91.5} \pm 0.0$ & $\mathbf{92.0} \pm 0.8$ & $90.9 \pm 1.4$ & $90.7^{\dagger}$ \\
\midrule
Splice acceptors & $91.6 \pm 4.7$ & $93.1 \pm 1.8$ & $\underline{94.8} \pm 0.4$ & $\mathbf{95.1}^{\dagger}$ \\
Splice all & $\underline{95.6} \pm 0.6$ & $95.3 \pm 0.6$ & $\mathbf{96.1} \pm 0.8$ & $\mathbf{96.1}^{\dagger}$ \\
Splice donors & $\mathbf{96.4} \pm 0.5$ & $\underline{95.9} \pm 0.3$ & $\mathbf{96.4} \pm 0.3$ & $95.8^{\dagger}$ \\
\midrule
Mean & $65.4 \pm 0.4$ & $65.3 \pm 0.1$ & $\mathbf{65.6} \pm 0.0$ & $\underline{65.5}^{\dagger}$ \\
\midrule
Average rank ($\downarrow$) & 2.61 & \underline{2.56} & \textbf{2.22} & 2.61 \\
\bottomrule\end{tabular}
\end{table*}

\begin{table*}[p]
\centering\small
\definecolor{paperSkipRoPE}{RGB}{228,235,248}
\setlength{\tabcolsep}{3pt}
\setlength{\aboverulesep}{0pt}\setlength{\belowrulesep}{0pt}
\caption{LoRA fine-tuning on the Genomics Long-Range Benchmark. Average rank is taken over the reported tasks, with average ranks for ties. Our LoRA results use one training seed. Best in \textbf{bold}, second best \underline{underlined}.}
\label{tab:theta2e9-2-variants}
\begin{tabular}{l>{\columncolor{paperSkipRoPE}}rr}
\toprule
Task & \multicolumn{1}{>{\columncolor{paperSkipRoPE}}c}{Skip-RoPE} & \multicolumn{1}{c}{Contiguous 64k} \\
\midrule
Causal eQTL (AUROC) & $ \mathbf{0.724} $ & $ \underline{0.716} $ \\
ClinVar (AUROC) & $ \mathbf{0.753} $ & $ \underline{0.730} $ \\
Bulk RNA ($R^2$) & $ \mathbf{0.590} $ & $ \underline{0.585} $ \\
CAGE ($R^2$) & $ \mathbf{0.348} $ & $ \underline{0.338} $ \\
Promoter (AUPRC) & $ \underline{0.729} $ & $ \mathbf{0.734} $ \\
Enhancer (AUROC) & $ \underline{0.831} $ & $ \mathbf{0.832} $ \\
Histone (AUPRC) & $ \mathbf{0.348} $ & $ \underline{0.336} $ \\
Accessibility (AUPRC) & $ \underline{0.120} $ & $ \mathbf{0.153} $ \\
\midrule
Average rank ($\downarrow$) & \textbf{1.38} & \underline{1.62} \\
\bottomrule\end{tabular}
\end{table*}

\end{document}